%% file: main.tex
\PassOptionsToPackage{hypertexnames=false}{hyperref}
\PassOptionsToPackage{dvipsnames}{xcolor}
\documentclass[letterpaper,twocolumn,10pt]{article}
\usepackage{usenix2019_v3}
\hypersetup{hidelinks}
\title{\FINCH: Adaptive Sampling for Systems Optimization}
\date{}
\newif\ifanonymous
\anonymousfalse
\ifanonymous
  \author{Anonymous Author(s)}
\else
  \input{80_authors}
\fi
\input{90_packages}
\input{91_commands}

\hypersetup{pdftitle={\systemname}}

\titlespacing*{\section}{0pt}{2.30ex}{1.30ex}
\titlespacing*{\subsection}{0pt}{2ex}{1ex}
\titlespacing*{\subsubsection}{0pt}{2ex}{1ex}
\makeatletter
\patchcmd{\@maketitle}{\vbox to 2.5in}{\vbox to 1.25in}{}{\errmessage{Title height patch failed}}
\patchcmd{\@maketitle}{\vskip 0.375in minus 0.300in}{\vskip 0.15in}{}{\errmessage{Title spacing patch failed}}
\makeatother

\begin{document}
\maketitle

\begin{abstract}
\input{10_abstract}
\end{abstract}

\section{Introduction}
\label{sec:introduction}
\input{20_intro}

\section{Background}
\label{sec:related}
\input{30_background}

\section{Case Study}
\label{sec:motivation}
\input{40_motivation}

\section{Design}
\label{sec:design}
\input{61_design}

\section{Implementation}
\label{sec:implementation}
\input{71_implementation}

\section{Evaluation}
\label{sec:evaluation}
\input{72_evaluation}

\section{Related Work}
\label{sec:relatedwork}
\input{74_related}

\section{Conclusion}
\label{sec:discussion}

\input{75_conclusion.tex}

\bibliographystyle{plainurl}
\bibliography{references}

\end{document}

%% file: 80_authors.tex
\author{
{\rmfamily\upshape Johannes Freischuetz\textsuperscript{1}\quad
Venkatesh Emani\textsuperscript{2}\quad
Shivaram Venkataraman\textsuperscript{1,3}}\\[.4em]
{\normalsize\upshape University of Wisconsin -- Madison\textsuperscript{1}\quad
Microsoft -- Gray Systems Lab\textsuperscript{2}}\\
{\normalsize\upshape ETH Zurich\textsuperscript{3}}
}

%% file: 90_packages.tex
\usepackage[dvipsnames]{xcolor}
\usepackage{etoolbox}
\usepackage{soul}
\usepackage{subcaption}
\usepackage{amsmath}
\usepackage{amsfonts}
\usepackage[noend]{algpseudocode}
\usepackage{algorithm}
\usepackage{mathtools}
\usepackage{graphicx}
\usepackage{xspace}
\usepackage{pifont}
\usepackage{pdfrender}
\usepackage{booktabs}
\usepackage{enumitem}
\usepackage{titlesec}

%% file: 91_commands.tex
\newcommand{\eat}[1]{}

\providecommand{\Description}[2][]{}

\newcommand{\plotlegendheight}{0.0482804\columnwidth}

\newcommand{\nginx}{NGINX\xspace}

\makeatletter

\newcommand{\algorithmicforeach}{\textbf{for each}}
\algdef{S}[FOR]{ForEach}[1]{\algorithmicforeach\ #1\ \algorithmicdo}
\makeatother

\newcommand{\cmark}{\color{ForestGreen}{\ding{51}}}%
\newcommand{\xmark}{\color{red}{\ding{55}}}%

\makeatletter
\newcommand\bigDiamond{\mathop{\mathpalette\bigDi@mond\relax}}
\newcommand\bigDi@mond[2]{%
  \vcenter{\hbox{\m@th
    \scalebox{\ifx#1\displaystyle 2\else1.2\fi}{$#1\Diamond$}%
  }}%
}
\newcommand\bigLozenge{\mathop{\mathpalette\bigL@zenge\relax}}
\newcommand\bigL@zenge[2]{%
  \vcenter{\hbox{\m@th
    \scalebox{\ifx#1\displaystyle 2\else1.2\fi}{$#1\blacklozenge$}%
  }}%
}

\newif\ifmarlin
\marlintrue
\newcommand{\systemname}{\ifmarlin Marlin\else Finch\fi}
\newcommand{\systemplotfile}[2]{\ifmarlin#2\else#1\fi}
\newcommand{\FINCH}{\texttt{\systemname}\xspace}
\newcommand{\finch}{\FINCH}
\newcommand{\Darwin}{\texttt{Darwin}\xspace}
\newcommand{\shinkaevolve}{\texttt{ShinkaEvolve}\xspace}
\newcommand{\funsearch}{\texttt{FunSearch}\xspace}
\newcommand{\alphaevolve}{\texttt{AlphaEvolve}\xspace}
\newcommand{\openevolve}{\texttt{OpenEvolve}\xspace}
\newcommand{\pacevolve}{\texttt{PACEvolve}\xspace}
\newcommand{\kernelevolve}{\texttt{KernelEvolve}\xspace}
\newcommand{\duodiscover}{\texttt{DuoDiscover}\xspace}
\newcommand{\robustkbench}{\texttt{robust-kbench}\xspace}
\newcommand{\cudalone}{\texttt{CUDA-L1}\xspace}
\newcommand{\letbarbariansin}{\text{Let the Barbarians In}\xspace}
\newcommand{\researchagents}{\text{Research-Driven Agents}\xspace}
\newcommand{\pie}{\texttt{PIE}\xspace}
\newcommand{\barbariansgate}{\text{Barbarians at the Gate}\xspace}
\newcommand{\vulcan}{\texttt{Vulcan}\xspace}
\newcommand{\policysmith}{\texttt{PolicySmith}\xspace}
\newcommand{\glia}{\texttt{Glia}\xspace}
\newcommand{\coral}{\texttt{CORAL}\xspace}
\newcommand{\vmsku}{\texttt{Standard\_D8as\_v6}\xspace}
\newcommand{\Dtwosvfive}{\texttt{D2s\_v5}\xspace}
\newcommand{\Dfourdsvfive}{\texttt{D4ds\_v5}\xspace}
\newcommand{\Deightldsvfive}{\texttt{D8lds\_v5}\xspace}
\newcommand{\Dfouradsvfive}{\texttt{D4ads\_v5}\xspace}
\newcommand{\Etwosvthree}{\texttt{E2s\_v3}\xspace}
\newcommand{\Efourdsvfour}{\texttt{E4ds\_v4}\xspace}
\newcommand{\Ffoursvtwo}{\texttt{F4s\_v2}\xspace}
\newcommand{\Feightsvtwo}{\texttt{F8s\_v2}\xspace}
\newcommand{\Dfoursvfive}{\texttt{D4s\_v5}\xspace}
\newcommand{\Deightdsvfive}{\texttt{D8ds\_v5}\xspace}
\newcommand{\stan}{\texttt{Stan}\xspace}

\newcommand{\schedext}{\texttt{sched\_ext}\xspace}
\newcommand{\scx}{\schedext}
\newcommand{\faiss}{\texttt{FAISS}\xspace}
\newcommand{\hnsw}{\texttt{HNSW}\xspace}
\newcommand{\ivfpq}{\texttt{IVF-PQ}\xspace}
\newcommand{\rocksdb}{\texttt{RocksDB}\xspace}
\newcommand{\duckdb}{\texttt{DuckDB}\xspace}

\newcommand{\tpch}{\texttt{TPC-H}\xspace}

\makeatother

\newcommand{\step}[1]{\ding{\numexpr181+#1\relax}}

%% file: 10_abstract.tex
Artificial intelligence (AI)-driven code evolution is increasingly used to automate the process of improving systems, but current methods are not well suited to the realities of systems optimization.
In particular, systems evaluations are expensive and noisy.
Performance can vary significantly between repeated runs on the same machine, across workloads, and across nominally identical machines.
This variability only increases as current methods attempt to distribute evaluations across machines.
Current frameworks do not reliably repeat evaluations, which allows lucky or machine-specific measurements to promote programs that later regress.
We present \FINCH, a variability and cost aware sampling and search strategy for automated systems optimization.
\FINCH models how each measurement depends on the program, the machine, and the workload, and splits its evaluation budget between remeasuring existing programs and generating new programs.

We integrate \FINCH into \Darwin and \shinkaevolve, two evolutionary search frameworks, and evaluate its ability to find generalizable performance improvements across 5 open-source production systems.
On systems with high measurement variability, \FINCH's improvements are 1.9 to 5.8 times those of distributed search with the same budget.
On low-variability systems, where existing policies perform well, it roughly matches or slightly beats the best search baseline.

%% file: 20_intro.tex
LLM-driven evolutionary search is being widely deployed to improve performance across software systems, ranging from GPU kernels~\cite{alphaevolve, kernelevolve, pac_evolve, cuda_l1}, CPU or cluster scheduling policies~\cite{alphaevolve, barbarians_at_the_gate, vulcan}, caching and congestion-control heuristics~\cite{vulcan, policysmith}, database and LLM-serving components~\cite{let_barbarians_in, glia, AISoftwareFactoryDataSystems}, and warehouse-scale production code~\cite{eco}.
Building on early successes in algorithmic discovery~\cite{ael_search, funsearch, alphaevolve}, modern frameworks~\cite{openevolve, shinka_evolve, skydiscover, DarwinEvolutionaryAgentSwarms} pair language-model mutations with automated evaluators to iteratively improve a target metric.
Figure~\ref{fig:traditionaldesign} shows this loop.
The framework maintains a program archive (\step{1}), starting with the initial program.
The search strategy (\step{2}) selects a parent and hands it to an agent for program mutation (\step{3}), producing a new program.
An evaluator checks this program (\step{4}) for correctness and benchmarks it on workloads (\step{5}), returning a performance score to the archive to guide future selections.

\input{figures/scx_runs.tex}
\input{figures/system_diagram.tex}
\input{figures/search_trees.tex}

Applying code evolution to improve large end-to-end systems that run on the cloud has significant promise. Even modest improvements (e.g., 5--10\%) can save millions of dollars when deployed at scale~\cite{protean2020hadary, AISoftwareFactoryDataSystems}. However, for such deployments, it is crucial that the code changes found are \emph{reliable and robust across workloads and machines}.
Finding robust improvements is hard for two reasons.
First, evaluations are expensive.
Compiling a full system, warming state, and running realistic benchmarks can take minutes to hours per candidate~\cite{vulcan, barbarians_at_the_gate, Ottertune, OpenTuner, TUNA}.
For instance, in our experiments, benchmarking each new version of the \scx Cosmos CPU scheduler on its 12 workloads takes 22 minutes on average.
Running just 100 iterations serially takes about 37 hours.
Second, a single measurement is unreliable.
Speed may differ between nominally identical cloud virtual machines (VMs) and from run to run due to hardware heterogeneity, OS state, virtualization overheads, and multitenancy~\cite{TamingPerformanceVariability, StatisticallySoundProfiling3, RigorousBenchmarkingReasonableTime, IaaSVariance, TUNA}, and the variability changes across workloads~\cite{TUNA, totuneornottotune, Llamatune}.
We call the differences between machines and between runs \emph{machine variability}, and the dependence on the workload \emph{workload sensitivity}.

Existing frameworks can address one of these problems, but not both.
To search quickly, they spread evaluations across many machines~\cite{funsearch, alphaevolve, shinka_evolve, ResearchDrivenAgents}.
With distributed search, a program's score also depends on which machine ran it, so the search can promote programs that only measured well during evolution, even if these gains are not reproducible.

To understand this, we compare two common parent-selection strategies that represent a number of prior approaches (see the last column of Table~\ref{tab:prior_variability}).
Search strategies that exploit the best-measured program are marked as \emph{Greedy}, while MAP-Elites~\cite{mapelites} is indicative of strategies that preserve a diverse population.
Figure~\ref{fig:search_trees} shows the first ten programs evaluated by each strategy.
The second program gets a lucky reading because it ran on a fast machine or when there was no noise.
Every later decision builds on this error.
MAP-Elites gives the lucky program only a few extra forks, but rarely exploits other promising regions enough to reach the best program in 10 iterations.
Greedy keeps forking the lucky program and entirely misses the best region.

Figure~\ref{fig:scx_runs} shows how such an issue can lead to failures. We run 10 trials each of distributed MAP-Elites and greedy searches that improve the \schedext Cosmos CPU scheduler~\cite{LinuxSchedExt} (see Section~\ref{sec:motivation} for details).
When we rerun the final programs on 100 VMs, every program is slower than expected.
MAP-Elites expected \(1.40\times\) speedup on average but realized only \(1.10\times\), while greedy expected \(1.38\times\) but realized only \(1.06\times\).
Worse yet, 6 of the 20 programs were slower than the original program, and 1 stalled the scheduler. Noisy evaluators can thus lead code-evolution frameworks to mistake ``randomness for signal''~\cite{let_barbarians_in}.

To avoid differences between machines, some prior approaches perform evolution on a single machine~\cite{robust_kbench, openevolve, pac_evolve}.
This takes up to \(7\times\) longer under the same evaluation budget. Furthermore, run-to-run noise can still mislead the search, and it can take many trials to determine whether a speedup (say, a 5\% improvement) holds~\cite{TamingPerformanceVariability}. Repeated evaluations compete with new programs for the same budget, so measuring every program multiple times can exhaust code-evolution budgets.

Thus, our central question in this paper is \emph{under a fixed evaluation budget, how can evolutionary search find code optimizations that deliver reliable wins?}
We present \FINCH, a search strategy for code evolution frameworks with two novel components: a variability-aware statistical performance model and a cost-aware adaptive measurement policy.

\FINCH is a search strategy that considers the program, the machine, and the workload behind each measurement.
Its hierarchical Bayesian model fits all collected measurements jointly, separating genuine program speedups from machine variability, workload sensitivity, and run-to-run noise through overlapping runs across machines.
For example, if every program runs faster on VM~1, the model attributes the speedup to VM~1 rather than to the programs measured there.
This discounts apparent wins caused by an unusually fast machine and predicts performance in unmeasured environments.

Second, \FINCH uses Expected Value of Sample Information (EVSI) per unit cost to decide what to do next.
It buys extra measurements when uncertainty could change which candidate wins and forks new programs once rankings are clear, preserving parallel throughput without promoting noisy flukes.
At each step, it estimates how much a measurement on a specific machine and workload, or a fork and its first measurement, is expected to improve the final choice.

\FINCH can be integrated into any modern evolution framework.
We implement it inside \Darwin (an evolution-based coding optimization framework developed at a large enterprise) and \shinkaevolve~\cite{shinka_evolve}, and evaluate five open-source systems against five baseline search strategies under matched budgets.
On systems with high measurement variability, \FINCH achieves \(1.9\times\) to \(5.8\times\) larger speedups than the best distributed baseline, while matching the best baselines on low-variability systems.
Across 61 additional systems, \FINCH's final programs average \(1.21\times\) speedup when rerun on 10 different VM configurations. In summary, this paper makes the following contributions:
\begin{itemize}[leftmargin=*]
  \setlength{\itemsep}{0pt}
  \setlength{\parskip}{0pt}
  \item A hierarchical Bayesian model that separates program improvements from machine and workload effects across an evolutionary lineage (Section~\ref{sec:design:stan-model}).
  \item A cost-aware EVSI sampling policy that balances re-measuring uncertain candidates across machines and workloads against generating mutations (Section~\ref{sec:design:evsi}).
  \item An evaluation on 66 open-source systems showing that \FINCH finds reliable performance wins across diverse systems (Section~\ref{sec:evaluation:newsys}).
\end{itemize}

%% file: figures/scx_runs.tex
\begin{figure}[t]
    \centering
    \hspace*{0.162\linewidth}\includegraphics[width=0.82\linewidth]{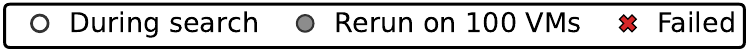}\\[1pt]
    \includegraphics[width=\linewidth]{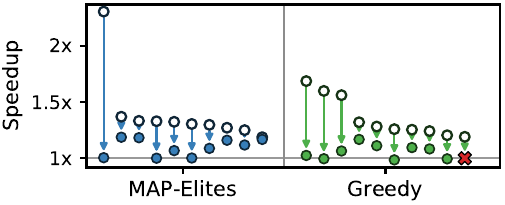}
    \vspace{-2ex}
    \caption{Final-program speedups from ten distributed MAP-Elites and ten greedy \scx evolutions on 10 VMs, measured during search (hollow) and rerun on 100 identical VMs (filled). All perform worse than predicted. Six are slower than the original, and one stalls the scheduler.}
    \Description{For each of 20 searches, an arrow points down from the speedup measured during the search (1.19x to 2.31x) to the speedup on rerun (0.99x to 1.19x; one greedy program that stalled the scheduler is marked with a cross at 1x). Every final program is slower on rerun than measured, and seven are within 1\% of the original program, slower, or failed.}
    \label{fig:scx_runs}
\end{figure}

%% file: figures/system_diagram.tex
\begin{figure}[t]
    \centering
    \includegraphics[width=.9\linewidth,page=9]{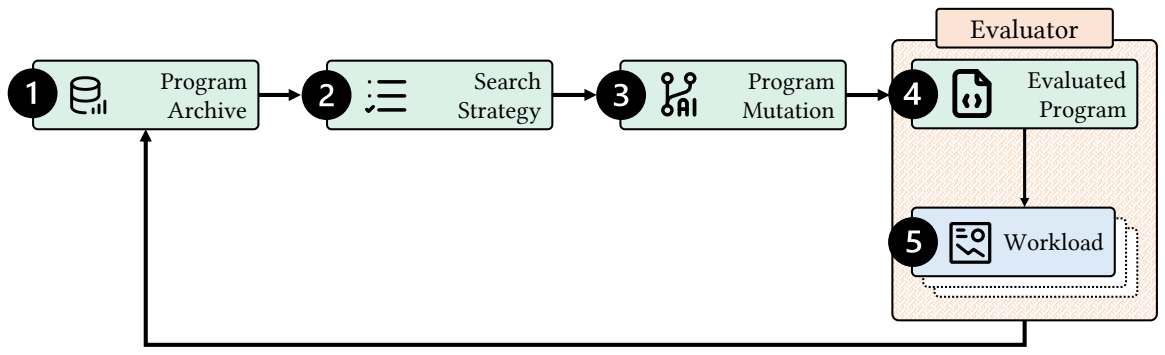}
    \caption{Modern evolution framework~\cite{alphaevolve, openevolve, pac_evolve, shinka_evolve}.}
    \label{fig:traditionaldesign}
    \label{fig:evolution_loop}
\end{figure}

%% file: figures/search_trees.tex
\begin{figure}[t]
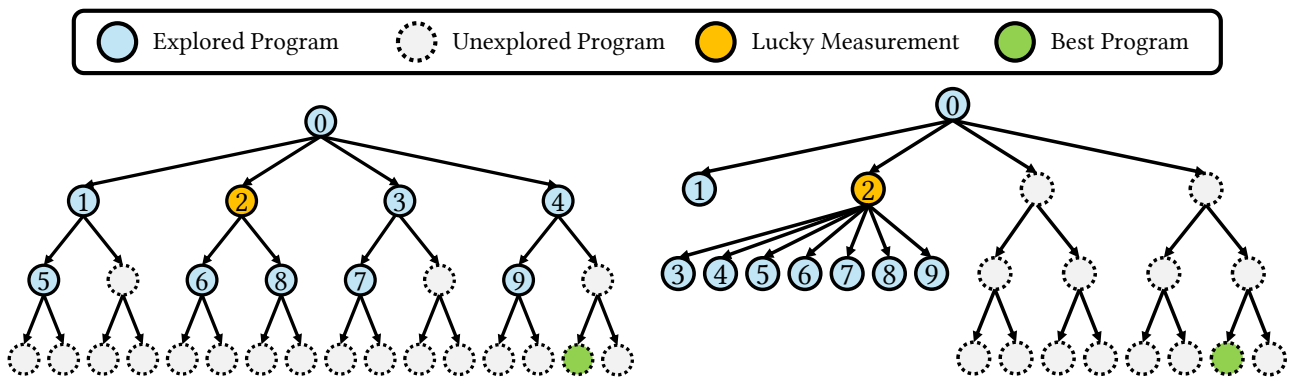

    \centering
    \includegraphics[width=.90\linewidth,page=7]{figures/images/FINCH_Figures.pdf}\\[1pt]
    \begin{subfigure}[t]{0.49\linewidth}
        \centering
        \includegraphics[width=\linewidth,page=5]{figures/images/FINCH_Figures.pdf}
        \caption{MAP-Elites}
        \label{fig:search_trees:map_elites}
    \end{subfigure}
    \hfill
    \begin{subfigure}[t]{0.49\linewidth}
        \centering
        \includegraphics[width=\linewidth,page=6]{figures/images/FINCH_Figures.pdf}
        \caption{Greedy}
        \label{fig:search_trees:greedy}
    \end{subfigure}
    \caption{How a lucky measurement (a program that performs much better than it normally would) misleads search under the same budget. Each node is a program and each edge a fork. Numbers indicate the order in which programs were generated. MAP-Elites spreads its forks across many parents and builds only shallow lineages, so it rarely reaches the best program. Greedy search keeps forking the program that measured best (program 2), even though its score was luck.}
    \Description{Two program trees with the same root. On the left, MAP-Elites has explored nine programs spread over four branches, two levels deep; the best program lies one level deeper and is unexplored. On the right, greedy search has forked the luckily measured program 2 eight times, while the branch that leads to the best program is unexplored.}
    \label{fig:search_trees}
\end{figure}

%% file: 30_background.tex
\input{figures/prior_variability.tex}
\noindent\textbf{Evolutionary agents.}
LLM-driven evolutionary agents use a language model to propose changes to programs, playing the role of random mutations in classic genetic algorithms~\cite{funsearch, ael_search, alphaevolve, openevolve, shinka_evolve, pac_evolve, skydiscover, DarwinEvolutionaryAgentSwarms}.
Unlike hand-written mutation rules, which make small random edits, the LLM can propose substantive rewrites.

\noindent\textbf{Why systems evaluation is different.}
In algorithmic discovery tasks, evaluators are typically fast and nearly deterministic, so a single scalar score from a fixed benchmark reliably guides selection~\cite{funsearch, ael_search, alphaevolve}.
In systems tasks, such as scheduler design, database optimization, and LLM serving~\cite{barbarians_at_the_gate, let_barbarians_in, glia}, evaluations are not free.
Each one builds the system and runs a benchmark, which costs machine time rather than LLM tokens.
The challenge is therefore not just whether an evolutionary loop can propose useful code changes, but whether its measurements are reliable enough to tell which changes will still help once deployed.

\noindent\textbf{How prior work handles variability.}
Table~\ref{tab:prior_variability} compares general-purpose code-evolution frameworks, works that target a specific optimization problem such as GPU kernels, and works that evaluate candidates mostly in simulators.

Most code-evolution frameworks trust a single reading per candidate~\cite{funsearch, kernelevolve, DarwinEvolutionaryAgentSwarms}.
Works that do re-measure candidates do so in an ad hoc way.
Some repeat specific programs one additional time~\cite{cuda_l1, ResearchDrivenAgents}.
Others first score candidates with a simulator or a fast proxy evaluator and then check the result on the real system~\cite{alphaevolve, vulcan, glia, duodiscover}.
None of them has a principled strategy for deciding which candidates or machines to re-evaluate, so lucky measurements can still steer their search.

In short, existing approaches cannot reliably separate a real program improvement from a favorable measurement.
Next, we use a case study to show how this misleads search.

%% file: figures/prior_variability.tex
\begin{table*}[t]
  \centering
  \scriptsize
  \setlength{\tabcolsep}{4pt}%
  \definecolor{baseME}{HTML}{2B6290}\definecolor{baseG}{HTML}{3B873A}%
  \newcommand{\bME}[1]{\textcolor{baseME}{ME\ifx\relax#1\relax\else-#1\fi}}\newcommand{\bG}[1]{\textcolor{baseG}{G\ifx\relax#1\relax\else-#1\fi}}%
  \newcommand{\hd}[2][c]{\begin{tabular}[b]{@{}#1@{}}#2\end{tabular}}%
  \newcommand{\na}{\textcolor{black!45}{--}}%
  \definecolor{markyellow}{HTML}{DDAA00}%
  \newcommand{\pmark}{\textcolor{markyellow}{\raisebox{0pt}[0pt][0pt]{\textpdfrender{TextRenderingMode=FillStroke,LineWidth=0.5pt,LineJoinStyle=1}{$\sim$}}}}%
  \begin{tabular}{@{}l p{0.345\textwidth} ccccccl@{}}
    \toprule
    Work & How it handles variability & \hd{Real\\system} & \hd{Whole\\codebase} & \hd{Workload\\aware} & \hd{Re-\\measures} & \hd{Targeted\\re-measuring} & \hd{Machine\\effects} & \hd[l]{Closest\\baseline}\\
    \midrule
    \funsearch~\cite{funsearch} & One reading per program; island populations & \cmark & \xmark & \xmark & \xmark & \xmark & \xmark & \bME{D}\\
    \alphaevolve~\cite{alphaevolve} & Mostly one reading per program; a simulator for scheduling & \cmark & \pmark & \pmark & \pmark & \xmark & \xmark & \bME{D}\\
    \openevolve~\cite{openevolve} & One reading per program; islands; some examples average runs & \cmark & \xmark & \pmark & \pmark & \xmark & \xmark & \bME{S}\\
    \shinkaevolve~\cite{shinka_evolve} & Optional repeated runs with Bayesian early stopping; islands & \cmark & \xmark & \pmark & \pmark & \xmark & \xmark & \bME{D}\\
    \pacevolve~\cite{pac_evolve} & Repeated timing on one GPU at a fixed clock; islands & \cmark & \xmark & \xmark & \pmark & \xmark & \xmark & \bME{S}\\
    \kernelevolve~\cite{kernelevolve} & Evaluates kernels remotely on a serverless platform & \cmark & \xmark & \pmark & \xmark & \xmark & \xmark & \bG{D}\\
    \duodiscover~\cite{duodiscover} & Fast proxy evaluators rechecked against true runs & \cmark & \cmark & \pmark & \pmark & \xmark & \xmark & \bG{D}\\
    \Darwin~\cite{DarwinEvolutionaryAgentSwarms} & One reading per program & \cmark & \cmark & \pmark & \xmark & \xmark & \xmark & \bME{D}\\
    \midrule
    \robustkbench~\cite{robust_kbench} & 2000 runs on one GPU; final kernels re-timed on other GPUs & \cmark & \xmark & \xmark & \pmark & \xmark & \pmark & \bME{S}\\
    \cudalone~\cite{cuda_l1} & 30-minute runs per GPU; re-checks outliers on another GPU & \cmark & \xmark & \xmark & \pmark & \xmark & \xmark & \bME{S}\\
    \letbarbariansin~\cite{let_barbarians_in} & Mostly simulators; isolated experiments; median of runs & \pmark & \xmark & \pmark & \pmark & \xmark & \xmark & \bME{S}\\
    \researchagents~\cite{ResearchDrivenAgents} & Replaces noisy VMs; trusts only results with little variance & \cmark & \cmark & \xmark & \pmark & \xmark & \pmark & \bG{D+}\\
    \midrule
    \pie~\cite{pie} & Deterministic simulator (gem5) & \xmark & \xmark & \xmark & \na & \na & \na & \bG{S}\\
    \barbariansgate~\cite{barbarians_at_the_gate} & Simulators & \xmark & \xmark & \pmark & \na & \na & \na & \bME{S}\\
    \vulcan~\cite{vulcan} & Simulators and an emulator; final run on a real CXL machine & \pmark & \xmark & \pmark & \pmark & \xmark & \xmark & \bME{S}\\
    \policysmith~\cite{policysmith} & Trace simulation; eBPF in the kernel on an emulated link & \pmark & \xmark & \xmark & \xmark & \xmark & \xmark & \bG{S}\\
    \glia~\cite{glia} & Mostly a simulator with ten seeds; one cloud experiment & \pmark & \xmark & \xmark & \pmark & \xmark & \xmark & \bG{S}\\
    \coral~\cite{coral} & Simulators and deterministic graders; one grader run per commit & \xmark & \cmark & \pmark & \na & \na & \na & \bG{S}\\
    \midrule
    \FINCH & Models machine effects; re-measures where decisions are close & \cmark & \cmark & \cmark & \cmark & \cmark & \cmark & \na\\
    \bottomrule
  \end{tabular}
  \caption{How prior work handles measurement variability.
    {\cmark}: built into the work's design; \pmark: partly or requires custom user code; {\xmark}: not done, or not described; \na: does not apply.
    Closest baseline: the search of Section~\ref{sec:evaluation:systems} that the work resembles most.
    The first portion indicates the search strategy: MAP-Elites (\bME{}) or greedy evolution of the best program (\bG{}).
    The second represents how the paper describes the evaluator setup, where (D) indicates distributed over machines and (S) a single machine.
    See Section~\ref{sec:related}.}
  \label{tab:prior_variability}
\end{table*}

%% file: 40_motivation.tex
We use a case study to demonstrate the pitfalls of existing evolution frameworks under machine variability and workload sensitivity, and to motivate the design of \FINCH.
We conduct all evolutions with \Darwin~\cite{DarwinEvolutionaryAgentSwarms}.
All evaluations are run on Azure VMs to mimic a production cloud environment.
All experiments use \vmsku VMs (8 vCPUs and 32~GiB of memory each).
To verify final programs, we use 100 VMs spread across several Azure regions.
Scheduling policies are a common target of LLM-driven code evolution~\cite{alphaevolve, barbarians_at_the_gate, vulcan}.
Our target system is the Cosmos CPU scheduler, built on \schedext~\cite{LinuxSchedExt}, the Linux framework for writing CPU schedulers as eBPF programs, and our benchmark is \rocksdb~\cite{RocksDBExperience} running the Yahoo! Cloud Serving Benchmark (YCSB)~\cite{YCSB} workloads A--F, each on a small (1M-record) and a large (10M-record) dataset.
We optimize the 90th-percentile (p90) request latency because latency-sensitive systems care most about their slowest requests.
A program's score is the geometric mean over these 12 workloads of its inverse p90 latency, so higher is better.

\phantomsection
\noindent\textbf{Setup.}
\label{sec:motivation:setup}
We use the evaluation loop shown in Figure~\ref{fig:traditionaldesign}, with a cluster of ten worker VMs for evaluation.
A central search policy assigns candidate programs to available workers, and each worker independently compiles and benchmarks %
its assigned candidate.
The returned measurements are merged into a shared search archive, from which the search continues.
Each search runs for 100 iterations.

\input{figures/system_variability.tex}
\input{figures/convergence_sched_ext.tex}

\phantomsection
\noindent\textbf{Code Evolution.}
\label{sec:motivation:sched_ext}
Figure~\ref{fig:system_variability} shows repeated runs of the unmodified Cosmos scheduler on the ten identically configured VMs of one distributed search, normalized to the mean of the slowest VM. 
For the same binary, the fastest VM (VM~1) scores 1.95\(\times\) higher than the slowest VM and 1.33\(\times\) the mean of the six other VMs, whose own means range from 1.00 to 1.73.
VMs also differ in how repeatable they are.
Runs on VM~1 have a coefficient of variation (CoV) of 5\%, and runs on the six other VMs 8--10\%.
VM~2 is the second-fastest VM (mean 1.81\(\times\)) but has a CoV of 15\%.
Two noisy VMs are bimodal, with CoVs of 25--30\%; the middle 90\% of their runs span from below the slowest VM (0.84\(\times\)) to above VM~1 (2.37\(\times\)).

In this experiment, code evolution optimizes this score by modifying \schedext.
Figure~\ref{fig:convergence_sched_ext} shows each reading on the same scale as Figure~\ref{fig:system_variability}, relative to the mean of the slowest VM.
As soon as either of the two fastest VMs has evaluated a program, they dominate the frontier.
From iteration 9 on, the best score always comes from VM~1 or VM~2, although they measured only 10 programs together.
The best of the readings on the other and noisy VMs is 1.85\(\times\), below what VM~1 and VM~2 measured for the initial program (2.19\(\times\) and 2.09\(\times\)).

This does not mean that programs measured on VM~1 and VM~2 are better.
These VMs start from a favorable machine environment (Figure~\ref{fig:system_variability}), so their raw scores are easier to promote.
Until iteration 92, every improvement in the best score is within 1\% of, or below, what the same VM measured for the initial program.
The final step, to 2.55\(\times\), is the only one that beats VM~1's own reading of the initial program, and only by 16\%.
The search reports a gain of 2.2\(\times\) over the initial program's score, but most of it comes from the machine, not the program.
The noisy VMs add a second problem, because a single reading there can place a child almost anywhere in their 0.84--2.37\(\times\) range.
\emph{A search must therefore record which machine took each reading and separate a program's gain from the machine it ran on.}

\phantomsection
\noindent\textbf{Code Deployment on Identical VMs.}
\label{sec:motivation:deployment}
When we rerun the final programs of the 20 distributed searches of Figure~\ref{fig:scx_runs} on 100 identically configured VMs, every one of them is slower than the search measured.
One final program is 1.20\(\times\) faster than the initial program on the median VM, but only 1.08\(\times\) on the 10th-percentile VM and 1.39\(\times\) on the 90th.
This spread is twice that of the initial program itself.
Part of it is unique to each program on each VM.
Even after removing each program's average gain, each VM's average speed, and measurement noise, a program's gain on a given VM varies by about 10\% standard deviation across the 20 final programs of Figure~\ref{fig:scx_runs}.
Another part is shared, because all programs on a given VM and workload gain more or less together, varying by about 6\%.
\emph{A search must therefore model how a program's gain varies across machines, not only its average.}

\input{figures/workload_variability.tex}
\input{figures/vm_workload_heatmap.tex}

\phantomsection
\noindent\textbf{Workload Sensitivity.}
\label{sec:motivation:workloads}
So far we have folded the 12 workloads into a single score, but a scheduler is deployed under many workloads, and they behave differently.
To see how, we run the initial Cosmos scheduler 100 times on each of 100 identically configured VMs and examine each workload separately.
Workloads differ in how noisy their measurements are.
Within one VM, 90\% of runs of small-dataset YCSB-B and YCSB-D stay within about 10--12\% of that VM's mean, while runs of large-dataset YCSB-A and YCSB-F range from 0.4$\times$ to 1.7$\times$ (Figure~\ref{fig:workload_variability}).
Small-dataset YCSB-E is bimodal, and on every VM, about 30\% of its runs are roughly 35\% slower than the rest.
Whether a run is slow does not depend on the VM, the time, or the previous run, but evolved schedulers are slow less often.
One possible cause is RocksDB's background compaction, which competes with the benchmark's threads for CPU, so the scheduler decides whether it keeps up.
Per-workload noise also explains part of the variability of the noisy VMs in Figure~\ref{fig:system_variability}, which combines the 12 workloads into one score.
Their slow runs come mostly from the write-heavy YCSB-A and YCSB-F, which run up to 8\(\times\) slower than in the same VM's fast runs, while most other workloads change by less than 30\%.

Grouping VMs by workload-performance pattern exposes contrasting clusters (Figure~\ref{fig:vm_workload_heatmap}).
On the 10M-row workloads, cluster C7 averages about 1.9\(\times\) the average VM on YCSB-A and YCSB-F, but runs 10\% to 21\% slower than average on YCSB-B and YCSB-C.
Cluster C1 reverses this pattern, running at 0.37--0.39\(\times\) speed on A and F, but 1.25--1.47\(\times\) on B and C.
YCSB-E, on the other hand, varies comparatively little across clusters.
Improved programs retain similar machine--workload patterns, and their gains also differ across workloads.
\emph{A search must therefore compare programs per VM and workload, and expect noise that differs by workload.}

\input{figures/child_over_parent.tex}

\phantomsection
\noindent\textbf{Small Code Changes.}
\label{sec:motivation:lineage}
Finally, a code change usually moves performance only a little.
If we run a distributed search that measures every program on all 10 VMs, half of the children are within 5\% of their parent's speed and 82\% within 10\% (Figure~\ref{fig:child_over_parent}).
On average, a child is about 3\% slower than its parent, so most edits do not help.
\emph{A parent's measurements are therefore a useful first estimate of its child's performance.}

%% file: figures/system_variability.tex
\begin{figure}[t]
    \centering
    \hspace*{0.108532\linewidth}\includegraphics[height=\plotlegendheight]{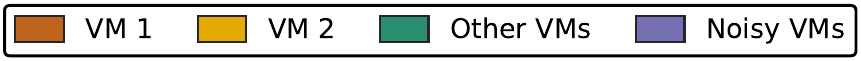}\\[1pt]
    \includegraphics[trim=0 0 0 15.7bp,clip,width=.8\linewidth]{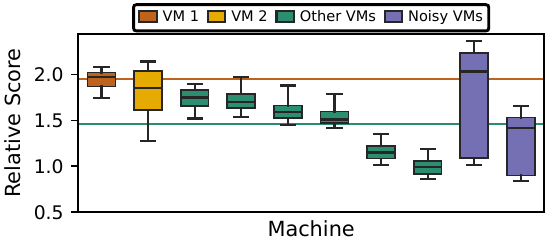}
    \caption{100 runs of the unmodified Cosmos scheduler on each of the ten identical VMs of one distributed search, normalized to the slowest VM's mean. The lines mark the means of VM~1 and of the six other VMs.}
    \Description{Box plots of relative score for ten VMs. VM 1 is tightly clustered around 1.95. VM 2 is centered near 1.8 with a wider box. Six other VMs have means between 1.0 and 1.73. Two noisy VMs have very wide boxes, one spanning about 1.0 to 2.37 and the other about 0.84 to 1.65.}
    \label{fig:system_variability}
\end{figure}

%% file: figures/convergence_sched_ext.tex
\begin{figure}[t]
    \centering
    \includegraphics[width=.9\linewidth]{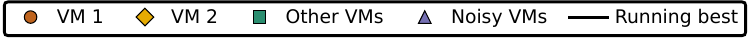}\\[1pt]
    \includegraphics[width=0.8\linewidth]{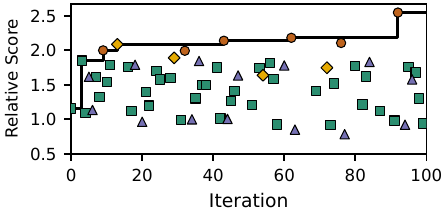}
    \caption{Convergence of a distributed code-evolution search on the VMs of Figure~\ref{fig:system_variability}. Each marker is one child's single reading, colored by the VM that measured it, and the line is the best score so far. See Section~\ref{sec:motivation:sched_ext}.}
    \Description{The legend is shown above a scatter plot of score versus iteration. After iteration 9, the running-best line consists only of VM 1 and VM 2 readings, rising from about 1.7 to 2.2 at iteration 92. Readings from the other and noisy VMs stay at or below 1.6.}
    \label{fig:convergence_sched_ext}
\end{figure}

%% file: figures/workload_variability.tex
\begin{figure}[t]
\centering
\includegraphics[width=.8\linewidth]{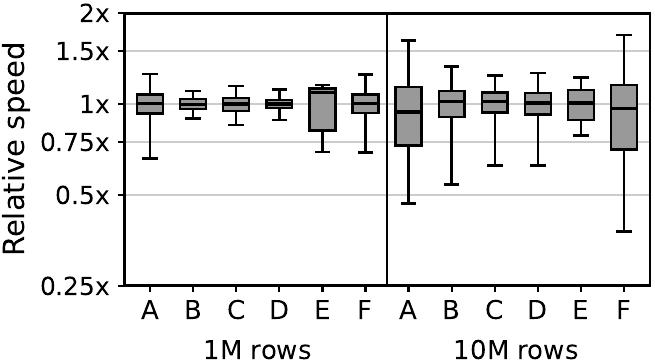}
\caption{Speed of the initial Cosmos scheduler on each YCSB workload, 100 runs on each of 100 identical VMs, relative to the mean of the same VM and workload.}
\Description{Box plots of relative speed for YCSB workloads A to F on 1M and 10M rows. On 1M rows most workloads stay close to 1x, while workload E has a wide lower box. On 10M rows workloads A and F vary most, from about 0.4x to 1.7x, while B, C, D, and E vary less.}
\label{fig:workload_variability}
\end{figure}

%% file: figures/vm_workload_heatmap.tex
\begin{figure*}[t]
    \centering
    \includegraphics[width=0.92\textwidth]{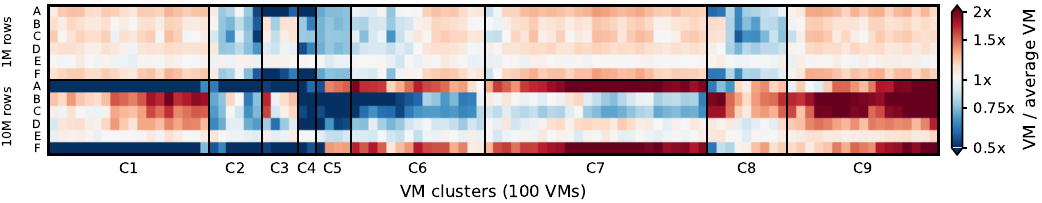}
    \caption{Speed of the initial program relative to the geometric-mean VM score for each workload on the \scx scheduler, using 100 VMs and 100 samples per pair. Columns are grouped into clusters by hierarchical clustering. See Section~\ref{sec:motivation:workloads}.}
    \Description{Speed of the initial program relative to the geometric-mean VM score on each workload on the \scx scheduler on 100 VMs for 100 samples each. Columns are grouped into clusters C1--C9 by hierarchical clustering. See Section~\ref{sec:motivation:workloads}.}
    \label{fig:vm_workload_heatmap}
\end{figure*}

%% file: figures/child_over_parent.tex
\begin{figure}[t]
\centering
\includegraphics[width=.7\linewidth]{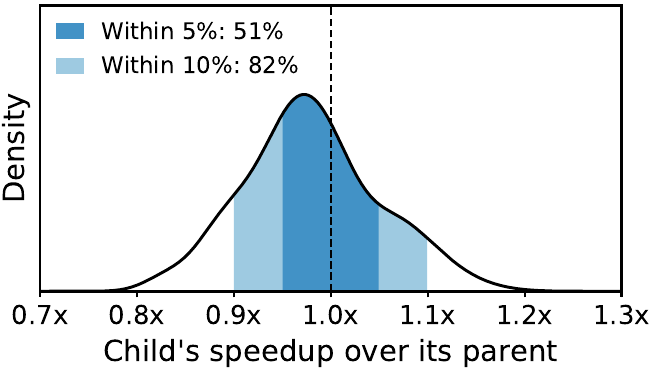}
\caption{Speed of each child relative to its parent in distributed \Darwin MAP-Elites searches that measure every program on all 10 VMs. Shading marks the children within 5\% and within 10\% of their parent.}
\Description{Density of the child's speedup over its parent, from about 0.7x to 1.3x, peaking just below 1.0x. 51 percent of children are within 5 percent of their parent and 82 percent within 10 percent.}
\label{fig:child_over_parent}
\end{figure}

%% file: 61_design.tex
\input{figures/finch_design.tex}

We introduce \FINCH, a variability and cost aware search strategy to resolve these issues.
Figure~\ref{fig:finch_design} shows how \FINCH integrates into a typical evolutionary framework (Figure~\ref{fig:traditionaldesign}).
\FINCH breaks the traditional evolution loop by adding a new resampling action the search can take: benchmarking an existing program again on a specific machine and workload.

The design of \FINCH consists of four interacting components.
First, \textbf{evaluators} run a program (\step{6}) on individual workloads (\step{7}) on demand and return readings tagged with the workload and worker machine to the program archive (\step{1}, Section~\ref{sec:design:workload_independence}).
A hierarchical Bayesian \textbf{performance model} (\step{2}) uses the archived performance data to separate program speedups from machine, workload, and run-to-run variability, producing predictive distributions (Section~\ref{sec:design:performance_model}).
\textbf{Action scorers} (\step{3}) use these distributions to estimate how much forking a child or resampling an existing program will improve the final choice, producing action values (Section~\ref{sec:design:action_scoring}).
Finally, an \textbf{action ranker} (\step{4}) compares these values per unit cost and sends either parent candidates to program mutation (\step{5}) or a program to an evaluator for resampling (Section~\ref{sec:design:action_ranking}).
\FINCH requests a new model fit as readings return to the archive, and as soon as a new program appears.

We follow one simplified example, motivated by our case study (Section~\ref{sec:motivation}), through each component.
This search has two VMs, VM~1 and VM~2, and two workloads, YCSB-A on 10M rows, which is noisy, and YCSB-B on 1M rows, which has relatively stable performance (Figure~\ref{fig:workload_variability}).
Program \(P\), a child of the root, has one reading: 1.30\(\times\) on VM~1 with YCSB-A.
Its child \(C\) has one reading: 1.05\(\times\) on VM~2 with YCSB-B.
A search that trusts these readings ranks \(P\) far above \(C\) and keeps forking \(P\), as in Figure~\ref{fig:search_trees}.

\subsection{Environment-Aware Measurements}
\label{sec:design:workload_independence}
\FINCH first changes what an evaluator reports.
Evaluators today typically report a single score per program.
Evaluators in \FINCH instead report a triple for every reading: the program's score over the baseline program, the workload that was run, and the machine it ran on.
We call each machine--workload pair an \emph{environment}.
To establish a reference, we measure the initial, or \emph{root}, program on every workload on every machine.
We can then convert each reading to a log speedup relative to the root program in the same environment, so that readings can be compared consistently across programs and machines:
\begin{equation}
  y_{pmw} = \log s_{pmw} - \log \bar{s}_{0mw}
  \label{eq:model:response}
\end{equation}
Here \(s_{pmw}\) is the score of program \(p\) on machine \(m\) and workload \(w\), where larger is better (for example, throughput or inverse latency), and \(\bar{s}_{0mw}\) is the root's geometric-mean score there (the mean of its log scores).
A positive \(y_{pmw}\) is an improvement.
Because the root is measured in every environment, this ratio removes raw speed differences between machines.
For example, VM~1 in Figure~\ref{fig:system_variability} scores the root about 1.9\(\times\) higher than the slowest VM does, so the ratio cancels this difference, and the same holds for speed differences that depend on the workload (Figure~\ref{fig:vm_workload_heatmap}).
Splitting measurements per benchmark instead of always running all the benchmarks also lets \FINCH choose where to sample.
At the same cost, a reading of a quiet workload says more about a program than a reading of a noisy one.

\subsection{Performance Model}
\label{sec:design:performance_model}
\label{sec:design:model}
\label{sec:design:stan-model}
\label{sec:design:score-weighting}
The goal of the performance model is to estimate a program's expected performance across machines and workloads, separated from the effects of the specific machines it ran on and run-to-run fluctuations.
Because our estimates will never be perfect, we also explicitly model our uncertainty in these predictions.
We use these estimates and uncertainties to decide what actions to take (Section~\ref{sec:design:action_scoring}).
We use a Bayesian modeling approach with every term in the model having a prior distribution. The prior indicates what we expect before seeing any data.
Fitting the model combines these priors with the readings into a posterior, so the priors matter most for programs with few readings.

The performance model has four main components, which Equations~\ref{eq:model:mean} and~\ref{eq:model:cell} combine:
\begin{gather}
  \eta_{pmw} =
    \underbrace{a_p + b_m + c_w}_{\mbox{\scriptsize main effects}}
    \;+\;\; \underbrace{r_{pw}}_{\mathclap{\mbox{\scriptsize lineage bias}}}
    \;\;+ \underbrace{I_{pw} + I_{pm} + I_{wm}}_{\mbox{\scriptsize interactions}}
    \label{eq:model:mean} \\
  \bar{y}_{pmw} \sim \mathcal{N}\bigl(\eta_{pmw},\, \sigma_{pmw}^2\bigr)
    \label{eq:model:cell}
\end{gather}
First, the main effects term models the independent contributions of the program, the machine, and the workload.
Second, the lineage effects capture how similar programs are to their parents.
Third, the interaction effects capture how pairs of these dimensions jointly influence performance beyond their individual effects.
We do not model a three-way interaction of program, machine, and workload, because it would add one parameter for every combination, so nothing could be learned about combinations that have not been measured.
These components add up to \(\eta_{pmw}\), the expected log speedup of program \(p\) on machine \(m\) and workload \(w\).
Finally, the measurement variability captures what these effects cannot explain.
We model \(\bar{y}_{pmw}\), the average of program \(p\)'s log-speedup readings in one environment, as normally distributed around \(\eta_{pmw}\).
Its variance \(\sigma_{pmw}^2\) depends on the environment and how many readings were taken (Section~\ref{sec:design:performance_model:noise}).
We describe each component below.

\phantomsection
\noindent\textbf{Main Effects.}
\label{sec:design:performance_model:main_effects}
The main effects capture how much each program, machine, and workload shifts performance on its own.
For a candidate program \(p\), \(a_p\) is its average log speedup over the root program across all machines and workloads (\(a_0 = 0\)).
Its prior is a normal distribution centered on its parent \(q\)'s effect, namely \(a_q\):
\begin{equation}
  a_p \sim \mathcal{N}\bigl(a_q,\; (\omega_p\,\sigma_a)^2\bigr)
  \label{eq:model:main}
\end{equation}
Before any readings, we expect a child to perform like its parent, with small changes more likely than large ones.
\(\sigma_a\) is the size of a typical edit, which we set to about 10\%, because most children run within 10\% of their parent (Figure~\ref{fig:child_over_parent}).
The \emph{edit scale} \(\omega_p\) lets some edits change more than others (Section~\ref{sec:design:performance_model:lineage}).

The machine effect \(b_m\) is how much more or less programs gain over the root on machine \(m\) than on the average machine, and the workload effect \(c_w\) does the same for workloads.
Because each reading is already relative to the root on the same machine, \(b_m\) does not capture a machine that is simply faster, but one where code changes help more.
For example, prefetching edits may help less on a VM where a noisy neighbor competes for the shared L3 cache.
Both have zero-mean normal priors, because before any readings we expect no systematic difference between machines or workloads.
The posterior then learns the mean and standard deviation of these effects from the data.

Applying this to our running example, suppose that other children of the root also measure about 10\% better on VM~1 than on VM~2.
The model then credits this 10\% to the machine effect \(b_{\text{VM1}}\) rather than to \(P\), so \(P\)'s own effect \(a_P\) drops to about 1.18\(\times\).
Without \(b_m\), every program that happened to run on VM~1 would look better than it is.

\phantomsection
\noindent\textbf{Lineage Effects.}
\label{sec:design:performance_model:lineage}
Next, we account for lineage effects, which capture the influence of a program's ancestry on its performance.
A child inherits most of its parent's code and usually performs similarly (Section~\ref{sec:motivation:lineage}), which matters because searches cannot afford enough evaluations to estimate every candidate independently in every dimension.
Each child program \(p\) starts from its parent \(q\)'s values for three terms: its average effect \(a_p\), its interaction vector \(U_p\) (Section~\ref{sec:design:performance_model:interactions}), and a lineage bias \(r_{pw}\), the part of its effect on workload \(w\) that its other terms do not capture.
For example, if a parent runs 10\% faster on YCSB-B than its other terms predict, its child starts out 10\% faster there too.
The child then differs from its parent by an offset in each term, which models the effect of its code change:
\begin{equation}
  \begin{aligned}
    a_p &= a_q + \omega_p\,\Delta a_p, \\
    U_p &= U_q + \omega_p\,\Delta U_p, \\
    r_{pw} &= r_{qw} + \omega_p\,\Delta r_{pw}
  \end{aligned}
  \label{eq:model:lineage}
\end{equation}
These offsets follow zero-mean normal priors, centered on no change because a child preserves most of its parent's code.
Before observing the child, we therefore expect behavior close to its parent's rather than an improvement or regression.
All three offsets are scaled by the edit scale \(\omega_p\), which has a log-normal prior.
This gives a flexible model of edit sizes, reflecting the many small changes and occasional larger departures seen in Figure~\ref{fig:child_over_parent}.
Because most edits are small, a reading of a child also partly tests its parent, so related programs share evidence instead of each needing its own readings.

In our running example, \(C\) has only one reading, so on its own the model knows little about \(C\), and nothing about the other three machine--workload pairs.
But \(C\) is a small change to \(P\), so the model can use \(P\) as a prior estimate for \(C\).
For example, the model predicts that \(C\) runs at about 1.18\(\times\), like \(P\), even on YCSB-A, which \(C\) has never run.

\phantomsection
\noindent\textbf{Interaction Effects.}
\label{sec:design:performance_model:interactions}
Main effects and lineage are not enough, because some programs specialize to particular workloads or machines, and some workloads behave differently on certain machines (Figure~\ref{fig:vm_workload_heatmap}).
We capture this specialization through pairwise interactions between programs, workloads, and machines.
We represent programs (\(U_p\)), workloads (\(V_w\)), and machines (\(Q_m\)) with vectors that capture their characteristics.
The interactions are weighted dot products.
\begin{equation}
  \begin{aligned}
    I_{pw} &= \gamma U_p \cdot V_w, \\
    I_{pm} &= \lambda U_p \cdot Q_m, \\
    I_{wm} &= g V_w \cdot Q_m
  \end{aligned}
  \label{eq:model:interactions}
\end{equation}
The interactions capture only how a program departs from its average on each workload and machine, so \(a_p\) remains the program's average speedup, which \FINCH uses to compare programs.
Like \(a_p\), each program's vector \(U_p\) has a normal prior centered on its parent's vector (Section~\ref{sec:design:performance_model:lineage}), so a child is expected to specialize like its parent.
Section~\ref{sec:implementation:model} describes how we fit these vectors and weights.

In our running example, \(P\) has no reading on VM~2 with YCSB-B, the environment where \(C\) was measured, so the model must predict it.
Suppose programs like \(P\) gain more on YCSB-A than on YCSB-B.
The interaction \(I_{pw}\) then lets the model give \(P\) separate speedups on the two workloads, for example 1.25\(\times\) on YCSB-A but only 1.10\(\times\) on YCSB-B.

\phantomsection
\noindent\textbf{Measurement Noise.}
\label{sec:design:performance_model:noise}
The terms above predict average log speedup, but measured averages can still differ from these predictions.
This error includes more than variation between repeated runs (Section~\ref{sec:motivation:deployment}).
For a candidate program, we split the variance \(\sigma_{pmw}^2\) in Equation~\ref{eq:model:cell} into three contributions, according to which readings share the error.
\begin{equation}
    \sigma_{pmw}^2 =
      \underbrace{\sigma_{e,pmw}^2}_{\mbox{\scriptsize run-to-run}}
      + \underbrace{\sigma_{\delta,pmw}^2}_{\mbox{\scriptsize program discrepancy}}
      + \underbrace{\sigma_{\nu,mw}^2}_{\mbox{\scriptsize env.\ noise}}
  \label{eq:model:noiseparts}
\end{equation}

\emph{Run-to-run noise} contributes variance \(\sigma_{e,pmw}^2\) to the measured average because executions vary.
We estimate this variation from repeated readings of the same program in the same environment.
Averaging more independent readings reduces this error's variance.

\emph{Program discrepancy} is a lasting difference between one program's performance in one environment and the model's prediction.
For example, a program-specific cache-layout conflict may repeatedly slow one workload on one VM, but not on other VMs, beyond what the low-rank interactions predict.
We estimate its variance \(\sigma_{\delta,pmw}^2\) from persistent gaps between measured averages and predictions.
Measuring the same program in other environments helps distinguish a local discrepancy from a change in its overall performance.

\emph{Environmental noise} is shared by all programs in one environment.
We estimate its variance \(\sigma_{\nu,mw}^2\) from how their readings move together.
Running other programs there helps distinguish a shared shift from a program discrepancy.
This shared error also includes uncertainty in the root reference used to normalize their readings.

We model these three components as independent zero-mean normal errors.
Thus, \(\sigma_{pmw}^2\) describes uncertainty in the measured average, not just the spread of individual runs.
Shared environmental noise makes different programs' averages correlated, so Stan fits them jointly rather than treating them as independent.

In our running example, runs of one program on one VM span 0.4\(\times\) to 1.7\(\times\) on YCSB-A with 10M rows (Figure~\ref{fig:workload_variability}).
\(P\)'s single reading of 1.30\(\times\) could therefore be off by a lot.
On YCSB-B with 1M rows, \(C\)'s reading of 1.05\(\times\) is accurate to about 10\%.
Several effects could make \(P\)'s reading too high.
The run may have been lucky, which is run-to-run noise.
Rerunning \(P\) on VM~1 would show this.
\(P\) may run unusually well on VM~1 but not elsewhere, which is a program discrepancy.
Running \(P\) on VM~2 would show this.
VM~1 may shift every new program's readings on YCSB-A by an amount we do not yet know, which is environmental noise.
Running other programs on VM~1 would show this.

\subsection{Action Scoring}
\label{sec:design:action_scoring}
\label{sec:design:evsi}
\label{sec:design:action_scoring:evsi_vs_ei}
\input{figures/sample_options.tex}
Once we have our model, we need to score potential actions to determine which are the most promising to take next.
We do this through an acquisition function called the Expected Value of Sample Information (EVSI)~\cite{NoisyBayesian2,KGCorrelated}.
Intuitively, EVSI measures how much we expect our decision to improve if we were to obtain the information from a particular action:
\begin{equation}
  \mathrm{EVSI} =
    \underbrace{\mathbb{E}_y\bigl[\max_p \mathbb{E}(V_p \mid y)\bigr]}_{\mbox{\scriptsize best after reading}}
    - \underbrace{\max_p \mathbb{E}(V_p)}_{\mbox{\scriptsize best now}}
  \label{eq:evsi:evsi}
\end{equation}
We use EVSI rather than Expected Improvement (EI)~\cite{BOWithNoise, ConstrainedBO}, which is common in Bayesian optimization, because our search space grows: every new program is highly uncertain, so EI would almost always fork.
EVSI instead values an action by how much it could change which program we pick.
It also accounts for the size of a gain: a big gain does not need many samples to confirm, so EVSI stops re-measuring it quickly.

We have two main actions that we want to consider: resampling an existing program to obtain more information about its performance, or forking a new program to explore new areas of the search space.
Each program can be measured on any machine and workload, so every program has one resample option per machine--workload pair (Figure~\ref{fig:sample_options}).
With $M$ machines and $W$ workloads, a program has $M \times W$ resample options, and \FINCH scores each of them.

We first describe how to score a resample, as it is simpler.
Because the resample action does not change the structure of the search space, Equation~\ref{eq:evsi:evsi} applies directly, with \(y\) the reading of the resample.

The fork action, on the other hand, has the potential to significantly alter the search space by introducing new programs.
A fork on its own provides no information, so its EVSI would be zero.
We therefore consider the combined action of forking and then immediately sampling the program to obtain information about its performance:
\begin{equation}
  \mathrm{EVSI}(\text{fork}) =
    \underbrace{\mathbb{E}_{y_c}\!\bigl[\max_{p,\,c} \mathbb{E}(V_p \mid y_c)\bigr]}_{\mbox{\scriptsize best after fork + sample of } c}
    - \underbrace{\max_p \mathbb{E}(V_p)}_{\mbox{\scriptsize best now}}
  \label{eq:evsi:fork}
\end{equation}

In our running example, the model now estimates \(P\) at 1.18\(\times\) and \(C\) at 1.15\(\times\) overall, but \(P\)'s estimate is very uncertain, because its only reading was on a very noisy workload.
\(C\), while still uncertain, is much more certain than \(P\) because its reading was on a less noisy workload.
Measuring \(P\) on VM~2 with YCSB-B could easily show that \(P\) is no better than \(C\), so it has a high EVSI, say 0.02, an expected gain of 2\% in the speedup of the program we pick.
Sampling \(C\) is less likely to change which program we pick, because its estimate is already relatively certain, so its EVSI is lower, say 0.003.
Forking \(P\) also has a significant EVSI, say 0.015, because a new child could outperform both \(P\) and \(C\), even though it is expected to perform like \(P\).

\subsection{Action Ranking}
\label{sec:design:action_ranking}
\input{figures/action_ranking.tex}
Now that we have defined how to score individual actions, we can use these scores to rank the actions and select the most valuable one.
One important thing to consider during this phase is the actual cost and feasibility of executing the actions.
For example, a machine may be busy evaluating another program, and thus it may be impossible to immediately execute a new sample on it.
Actions also differ in cost.
A resample costs one benchmark evaluation, while a fork costs an LLM mutation plus the child's first screening evaluation.
We resolve this by assigning each action a fixed cost (Section~\ref{sec:evaluation:luna60} gives the values we use) and choosing the feasible action with the highest value per unit cost:
\begin{equation}
  a^{*} = \operatorname*{arg\,max}_{a \,\in\, \text{feasible actions}}
    \frac{\mathrm{EVSI}(a)}{\mathrm{cost}(a)}
  \label{eq:evsi:rule}
\end{equation}
Figure~\ref{fig:action_ranking} shows an example ranking.
Each entry is either a resample of an existing program or a fork, and names the machine and workload to measure.

In our running example, a resample costs \$0.036 and a fork costs \$0.436, the LLM call plus the child's first reading (Section~\ref{sec:evaluation:luna60}).
Per dollar, measuring \(P\) on VM~2 with YCSB-B scores 0.56, sampling \(C\) scores 0.08, and forking \(P\) scores 0.03.
So while a fork seemed attractive because of its high EVSI, it is worth far less per dollar than re-measuring \(P\) on an available machine.

%% file: figures/finch_design.tex
\begin{figure*}[t]
    \centering
    \includegraphics[width=.9\textwidth,page=10]{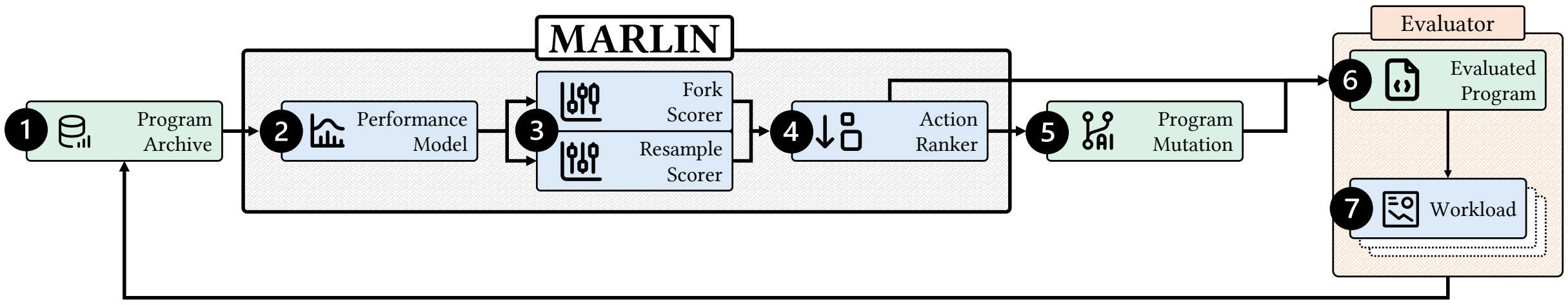}
    \caption{\FINCH in an evolutionary search loop. The performance model (\step{2}) uses readings from the program archive (\step{1}) to capture variability across programs, machines, and workloads. Action scorers (\step{3}) value forks and resamples, and the action ranker (\step{4}) compares these values per unit cost. A fork goes through program mutation (\step{5}); either action supplies a program (\step{6}) to benchmark on a workload (\step{7}), with readings returned to the archive.}
    \Description{Architecture diagram of FINCH integrated into an evolutionary search loop. Numbered boxes identify components rather than steps or data flows: program archive (1), performance model (2), fork and resample scorers (3), action ranker (4), program mutation (5), evaluated program (6), and workload (7). The model uses archived readings to produce predictive distributions, the scorers value forks and resamples, and the ranker chooses an action by value per unit cost. A fork mutates a parent; a resample bypasses mutation. The evaluator benchmarks the resulting program on a workload and returns readings to the archive.}
    \label{fig:finch_design}
\end{figure*}

%% file: figures/sample_options.tex
\begin{figure}[t]
    \centering
    \includegraphics[width=.3\linewidth,page=3]{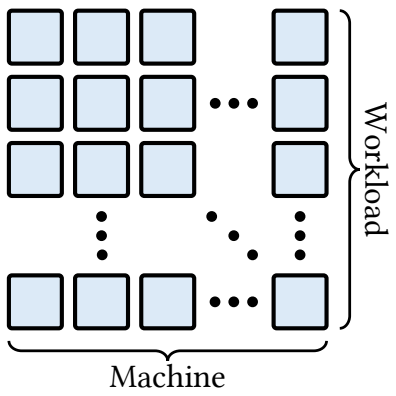}
    \caption{The resample options for one program: one cell per machine--workload pair. See Section~\ref{sec:design:action_scoring}.}
    \Description{A grid of cells with machines along the horizontal axis and workloads along the vertical axis; each cell is one machine--workload pair on which the program can be measured.}
    \label{fig:sample_options}
\end{figure}

%% file: figures/action_ranking.tex
\begin{figure}[t]
    \centering
    \includegraphics[width=.99\linewidth,page=4]{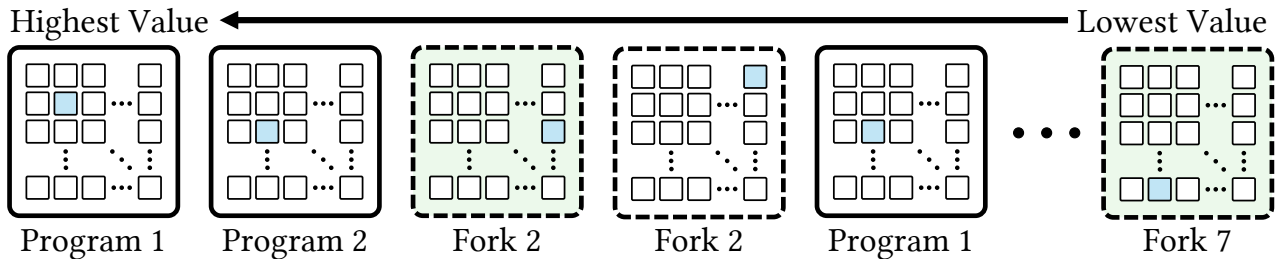}
    \caption{An example ranking of actions, from most to least valuable per unit cost. Solid borders are existing programs (resamples). Dashed borders are forks whose child does not exist yet. The highlighted cell in each entry is the machine and workload to measure. See Section~\ref{sec:design:action_ranking}.}
    \Description{A row of program grids ordered by rank: Program 1, Program 2, Fork 2, Fork 2, Program 1, and Fork 7. Programs have solid borders and forks have dashed borders with a green fill. Each grid has one highlighted machine--workload cell.}
    \label{fig:action_ranking}
\end{figure}

%% file: 71_implementation.tex
We implement \FINCH as a search strategy inside \Darwin for our main evaluation, and inside \shinkaevolve~\cite{shinka_evolve} for comparison.
Both frameworks make their own decisions on how to mutate, evaluate, and archive programs.
The insights and modeling in this paper are our own, but we used AI coding agents to assist with implementing portions of the system.

\subsection{Model Implementation}
\label{sec:implementation:model}
\label{sec:implementation:posterior-fitting}
We implement the performance model described in Section~\ref{sec:design:performance_model} in \stan~\cite{stan}, a probabilistic programming language that samples the posterior given the model priors.

Each latent vector in the interaction terms (Section~\ref{sec:design:performance_model:interactions}) has three dimensions.
A few dimensions suffice because programs specialize along only a few directions.
When we rerun the 20 final programs of Figure~\ref{fig:scx_runs} on 100 VMs and 12 workloads, two dimensions explain 64\% of how their gains differ across workloads, and the rest is no larger than the expected measurement noise.
Few dimensions also mean few parameters per program, so a reading of a program on one workload also informs its predictions on the others.

\subsubsection{Fitting the Model}
\label{sec:design:performance_model:fitting}
Searches have few readings per program, so the fit must not spend them on redundant parameters.
The model sees the interaction terms through their sum \(I_{pw}+I_{pm}+I_{wm}\), rather than observing each term separately.
To avoid multiple latent representations, we fit the model in two phases.
First, we fix orthonormal coordinates for workloads and machines, and fit separate workload interaction directions and their strength from the data.
We use separate workload vectors for program and machine interactions, both denoted \(V_w\) in the design.
We then hold these estimates fixed and fit the program vectors and remaining parameters with Stan.
This is reasonable because the latent space is freely rotatable, meaning we can still represent the same interactions as before.
Without these fixed coordinates, however, our fits had poor \(\hat{R}\) values and frequently failed to converge even after 30 minutes, far beyond our fitting budget.

We sample the posterior with Stan's No-U-Turn Sampler (NUTS), using four chains with 200 warmup iterations and 750 draws each.
\FINCH accepts a fit only if it passes standard convergence checks, such as no divergent transitions, agreement across chains, and sufficient effective sample size.
It extends a failing fit once by up to 1,200 draws per chain, within a 600-second limit, and otherwise keeps the last accepted posterior.
Warm-starting the sampler's tuning from the previous fit and non-centered parameterizations speed up sampling without changing the model.
A fit takes 18 seconds on average, and 90\% of fits finish within 34 seconds.

\subsection{Integration and Scheduling}
\label{sec:implementation:machine_scheduling}
\label{sec:implementation:model_integration}
\FINCH needs three features from the evaluation harness.
A datastore must keep multiple readings per program, each tagged with its machine and workload.
The harness must be able to run a task on a chosen machine, and the evaluator must be able to run a subset of the workloads.
Everything else is contained in our search strategy module, which in existing frameworks selects the parent for the next generation (Figure~\ref{fig:evolution_loop}).
A fork action lets the framework mutate the chosen parent as usual, but the new program receives only one screening reading on one machine and workload, scheduled ahead of other samples.
A resample action re-evaluates an existing program on the chosen machine and workload.

Fits run asynchronously, and the search keeps acting on the last posterior available. Since a single reading does not change the distributions significantly,
\FINCH refits after every five new readings, and immediately when a new program appears.
Until the next refit, we do not choose the same action more than once, because the posterior does not yet include that action's result.

%% file: 72_evaluation.tex
In this section, we evaluate whether \FINCH finds robust improvements with less evaluation effort than traditional code evolution.
Within each comparison, we match \FINCH's budget to the baselines where the baseline runs a fixed number of iterations, each with one candidate generation and one evaluation of every workload. 

\subsection{Systems and Workloads}
\label{sec:evaluation:systems}

\input{figures/eval_systems.tex}

Table~\ref{tab:eval-systems} lists the five systems, their within- and between-machine variability, and search runtimes.

\nginx~\cite{nginx}, two \faiss~\cite{faiss} indexes, and \scx~\cite{LinuxSchedExt} provide multiple workloads with differing variability.
We minimize p90 latency for \scx and maximize throughput for the other systems.
\duckdb~\cite{duckdb} serves as a stress test for \FINCH where we expected limited gains.
With only one \tpch workload and very low variability across machines, \FINCH cannot save effort by skipping evaluations, and with little measurement uncertainty to resolve, there is also limited opportunity to benefit from either adaptive sampling or the variability-aware model.
Section~\ref{sec:evaluation:newsys} extends the evaluation to 61 additional systems.

\noindent\textbf{Baselines.}
We compare \FINCH against 5 different search strategies that prior works have used.
MAP-Elites~\cite{mapelites} preserves a diverse population, while greedy search always forks the best-measured program.
Each runs either on a single machine or distributed over a cluster, giving the ME-S, ME-D, G-S, and G-D baselines mapped to prior work in Table~\ref{tab:prior_variability}.
The fifth baseline, \emph{All-hosts}, tests whether exhaustive measurement is enough to handle variability by measuring every new program on all machines in the cluster.

\noindent\textbf{Search and Re-evaluation.}
Unless otherwise stated, each search runs on one cluster with one orchestrator and ten evaluation workers.
We typically use ten such clusters to run ten searches and then perform re-evaluation across all 100 workers. %
Each search selects the program with the highest measured score for MAP-Elites and greedy, the highest all-machine average for All-hosts, or the highest posterior mean for \FINCH.
We rerun each selected program and the original on every worker, collecting 100 samples per program to measure speedup.

\subsection{Distributed Search with GPT-6 Luna}
\label{sec:evaluation:luna60}

\input{figures/luna250_distributed.tex}

We compare \finch with the baselines across the five systems when using GPT-6 Luna as the model for program mutations. %
The budget we use is 100 baseline iterations, where each iteration consumes roughly \$0.40 per new program and \$0.036 per evaluation per workload.
Given this budget, \FINCH spends 17.7\% on LLM tokens for new programs on average, compared with 24.4\% for the baselines.
The difference reflects \FINCH's ability to spend budget on additional measurements of existing programs rather than always generating a new one.
We perform code evolution on 10 clusters and report the speedup of final programs in Figure~\ref{fig:eval-distributed}. %

The systems are sorted from least noisy (\duckdb) to most variable (\scx).
The exact variability is shown in Table~\ref{tab:eval-systems}.
Greedy performs well under low variability, while MAP-Elites becomes stronger as variability increases.
Measuring every program on all hosts reduces noise but consumes too much budget to match \FINCH.

\FINCH, on the other hand, is always the best methodology in the distributed case.
The final program from \FINCH is on average at a depth of 7.6 forks in the search tree, against 3.1 for distributed greedy and 2.5 for distributed MAP-Elites.
\FINCH goes deeper on every system, and no distributed baseline's final program is more than 6 forks deep.
This allows \FINCH to stack improvements over several generations, rather than hoping for large changes.

On \duckdb, \FINCH's 7\% advantage over greedy is within the between-search variation, so we consider it a tie.
On higher-variability systems, \FINCH is better than the best baseline by 38\% on \nginx, 137\% on \ivfpq, 94\% on \hnsw, and 53\% on \scx.

\subsection{Single Machine Ablation}
\label{sec:evaluation:luna_single}

\input{figures/luna250_single.tex}

For the single-machine comparison, we keep the orchestrator but use only one worker per search instead of ten.
\FINCH still uses the ten-worker cluster, because some regressions only show up on other machines.
At the same budget, single-machine baseline searches take \(3.9\times\) as long on average as their distributed counterparts (Table~\ref{tab:eval-systems}).
Figure~\ref{fig:eval-single} shows the speedup when each method is re-evaluated on 100 workers.

Single-machine baselines outperform \FINCH on \duckdb and roughly tie on \hnsw.
\FINCH achieves 131\%, 48\%, and 78\% larger gains than the best baseline on \nginx, \ivfpq, and \scx, respectively.

Even more importantly, on \scx, \FINCH is able to detect programs that would crash when deployed to another machine, which the single machine baselines cannot.
Both single-machine baselines have 1 run out of 10 that crashed when deployed to the 100-machine cluster.
This is because the scheduler had a liveness issue on certain machines and, after 5 seconds, exited the user-space scheduler and reverted to the default scheduler.

\subsection{Distributed Search with GPT-5.5}
\label{sec:evaluation:gpt55}

We repeat the distributed comparison using GPT-5.5 for program mutations, on the same five systems.
In this case, we set our budget to match 250 baseline iterations. However, given that GPT-5.5 is a more expensive model, new programs cost roughly \$10 instead of \$0.40.
Thus, tokens dominate the budget because of the high cost of new programs.
\FINCH spends 68.9\% of its budget on them on average, while the baselines spend 94.7\%.
Because of cost limitations, we only report one search per method and system.

\input{figures/eval_gpt55.tex}
\FINCH leads or nearly ties the best distributed baseline in the reruns (Figure~\ref{fig:eval-gpt55}).
As with GPT-6 Luna, \FINCH's final programs are deeper.
\FINCH has, on average, 9.2 forks from the initial program, against 4.6 for greedy and 2.8 for MAP-Elites.
Compared with GPT-6 Luna, \FINCH's advantage over the best distributed baseline grows on \hnsw and \scx, where its gains are 2.87\(\times\) and 7.97\(\times\) the baseline's, versus 1.94\(\times\) and 1.53\(\times\) with Luna, and narrows on \nginx and \ivfpq. 
These models come from different LLM generations, which may contribute to these differences.
Understanding how LLM selection affects programs found is left to future work.
Currently, we assume the user picks the LLM to use.

\subsection{Using a Different Harness}
\label{sec:evaluation:shinkaevolve}

Next, to show that our techniques generalize across harnesses, we implement \FINCH inside \shinkaevolve~\cite{shinka_evolve}.
To keep the results comparable, we use the same coding agent (GPT-6 Luna), evaluators, and 10-worker setup as with \Darwin, and rerun each pick on the same 100 workers.
\shinkaevolve places the code it evolves in the model's context, but only the \scx scheduler fits.
For the other four systems, we mark the regions that \shinkaevolve may edit, chosen where \Darwin's searches found their improvements.
This makes the search easier, but also limits which improvements it can find, so these speedups are not comparable to those of \Darwin.

\input{figures/eval_shinka.tex}
Figure~\ref{fig:eval-shinka} shows the rerun speedup of \shinkaevolve with and without \FINCH.
\FINCH increases \shinkaevolve's gain by 3.64\(\times\) on \ivfpq, 1.98\(\times\) on \hnsw, and 1.66\(\times\) on \scx, and ties on \duckdb (1.090\(\times\) against 1.086\(\times\)).
On \nginx, \FINCH is slightly behind (1.030\(\times\) against 1.041\(\times\)).
Six of ten \shinkaevolve picks speed up one of nine workloads, pipelined 1\,KB requests, by 2.6\(\times\), but slow keep-alive connections and static 1\,KB files by about 15\%.
\FINCH detects these regressions on other workloads and rejects such programs, trading about one percentage point of average speedup for avoiding these slowdowns.

\subsection{Convergence}
\label{sec:evaluation:convergence}

\input{figures/finch_convergence_relative.tex}

Figure~\ref{fig:finch-convergence} shows how quickly \FINCH reaches the final speedup achieved by the best distributed baseline.
At each budget point, we select the program using only the readings available then, but plot its predicted speedup using all readings collected by the end of that search.
A curve can dip when \FINCH switches to a program that looks better at the time but has a lower final prediction.
This is most pronounced on \hnsw, where the final programs gain only about 2\% while a single reading varies by 17\% (Table~\ref{tab:eval-systems}).

To account for search-time overestimation (Section~\ref{sec:motivation:deployment}), we subtract the difference between the final program's predicted and independent rerun speedups from every point in that search's curve.
Corrected speedups below 1 are shown as no gain.
This is deliberately very conservative, since early picks generally have more data, and therefore less error.
Predicted speedups average just 2.7\% above independent rerun measurements.
The baseline reference uses rerun performance directly.
Overall, with this conservative estimate, we find that \FINCH stays above the best baseline's final gain from about 52\% of the budget on \ivfpq, 60\% on \nginx, 68\% on \scx, 88\% on \hnsw, and 94\% on \duckdb, where \FINCH and the best baseline end close to a tie.

\subsection{Applying \FINCH to Open-Source Systems}
\label{sec:evaluation:newsys}
\input{figures/eval_newsys_boxes.tex}

To test that our method generalizes to new systems, we ran one \FINCH search on 61 additional systems, ranging from vector search and compression to databases, storage, and network services. %
Overall, during search, \FINCH estimates a geometric-mean speedup of 1.25\(\times\) for the final program, and for 48 of the 61 systems the 90\% credible interval lies above 1.
This interval contains 90\% of the probability the model assigns to the true speedup.

To test generalization, we also reran the improved programs on 10 different Azure VM configurations with different CPU types, core counts, memory sizes, and storage configurations.
We use one VM of each type, namely \Dtwosvfive, \Dfourdsvfive, \Deightldsvfive, \Dfouradsvfive, \Etwosvthree, \Efourdsvfour, \Ffoursvtwo, \Feightsvtwo, \Dfoursvfive, and \Deightdsvfive.
On the 61 systems rerun on all 10 configurations, these programs showed on average 1.21\(\times\) speedup, close to the 1.25\(\times\) that we estimated during search. For 41 of them the rerun's 90\% interval lies above 1 (Figure~\ref{fig:eval-newsys}).
Of these 61 systems, 29 achieve an average rerun speedup above 1.10\(\times\), which we regard as a definitively meaningful win.
We note that such modest gains can be valuable at cloud deployment scale~\cite{AISoftwareFactoryDataSystems}.
We plan to prepare upstream pull requests for these optimizations after further correctness checks and validation.

%% file: figures/eval_systems.tex
\begin{table}[t]
  \centering
  \footnotesize
  \setlength{\tabcolsep}{3pt}
  \begin{tabular}{@{}lrrrrr@{}}
    \toprule
     & DuckDB & \nginx & IVFPQ & HNSW & Cosmos \\
    \midrule
    Workloads & 1 & 9 & 16 & 9 & 12 \\
    Spread of one reading & 2.7\% & 5.7\% & 8.8\% & 17.1\% & 25.6\% \\
    \quad between machines & 2.3\% & 5.7\% & 8.2\% & 16.8\% & 24.4\% \\
    \quad on one machine & 1.3\% & 0.3\% & 3.0\% & 3.4\% & 7.6\% \\
    \midrule
    \multicolumn{6}{@{}l}{\emph{Hours per search}} \\
    \FINCH & 9.5h & 3.8h & 8.5h & 5.0h & 5.7h \\
    MAP-Elites, distributed & 10.3h & 3.9h & 10.2h & 4.7h & 5.5h \\
    Greedy, distributed & 11.5h & 3.5h & 6.2h & 4.8h & 5.8h \\
    MAP-Elites, all hosts & 22.7h & 4.4h & 8.0h & 3.4h & 8.9h \\
    MAP-Elites, one machine & 16.9h & 18.9h & 43.9h & 4.2h & 34.7h \\
    Greedy, one machine & 16.8h & 18.9h & 44.5h & 4.0h & 34.7h \\
    \bottomrule
  \end{tabular}
  \caption{Evaluated systems, ordered by variability.}
  \label{tab:eval-systems}
\end{table}

%% file: figures/luna250_distributed.tex
\begin{figure}[t]
  \centering
  \hspace*{0.116897\columnwidth}\includegraphics[height=\plotlegendheight]{figures/images/luna250/\systemplotfile{luna250_bars_legend_distributed_row.pdf}{luna250_bars_legend_distributed_row_marlin.pdf}}\\[1pt]
  \includegraphics[width=0.8\columnwidth]{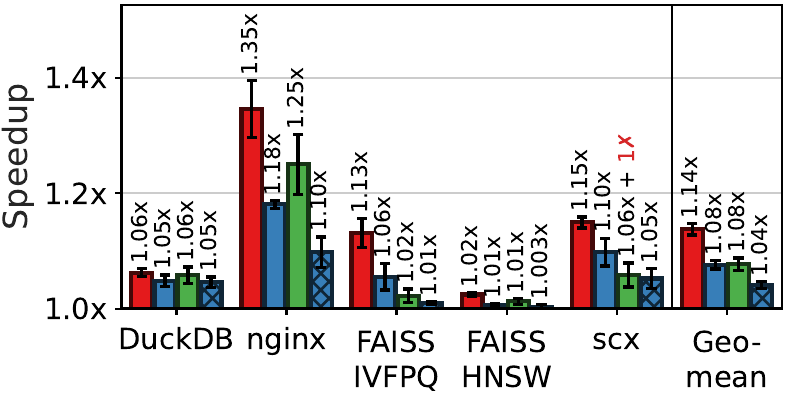}
  \caption{Rerun speedup of \FINCH against distributed baselines. Plots show mean speedup and standard error, and {\xmark} indicates a program that crashed on redeployment.}
  \label{fig:eval-distributed}
\end{figure}

%% file: figures/luna250_single.tex
\begin{figure}[t]
  \centering
  \hspace*{0.118477\columnwidth}\includegraphics[height=\plotlegendheight]{figures/images/luna250/\systemplotfile{luna250_bars_legend_single_row.pdf}{luna250_bars_legend_single_row_marlin.pdf}}\\[1pt]
  \includegraphics[width=0.8\columnwidth]{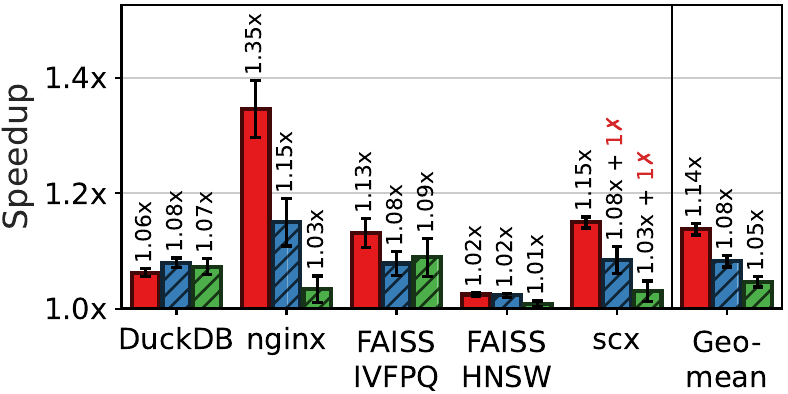}
  \caption{Rerun speedup of \FINCH against the single-machine baselines. Plots show mean speedup and standard error, and {\xmark} indicates a program that crashed on redeployment.}
  \label{fig:eval-single}
\end{figure}

%% file: figures/eval_gpt55.tex
\begin{figure}[t]
  \centering
  \hspace*{0.117645\columnwidth}\includegraphics[height=\plotlegendheight]{figures/images/luna250/\systemplotfile{gpt55x_bars_legend_row.pdf}{gpt55x_bars_legend_row_marlin.pdf}}\\[1pt]
  \includegraphics[width=0.8\columnwidth]{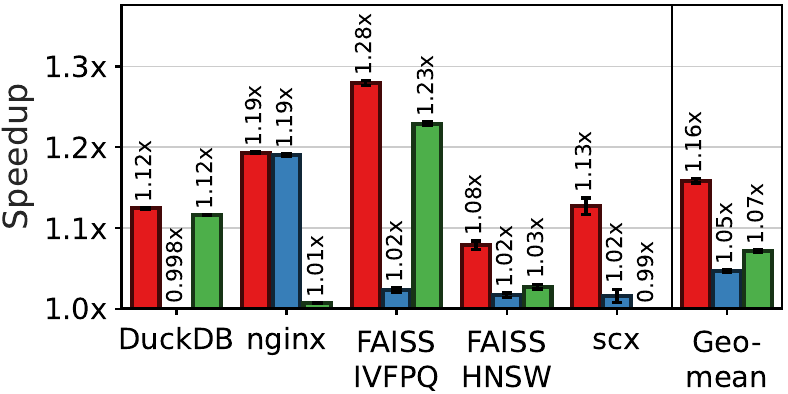}
  \caption{Rerun speedup with GPT-5.5.}
  \label{fig:eval-gpt55}
\end{figure}

%% file: figures/eval_shinka.tex
\begin{figure}[t]
  \centering
  \hspace*{0.137313\columnwidth}\includegraphics[height=\plotlegendheight]{figures/images/luna250/\systemplotfile{shinka_bars_legend_row.pdf}{shinka_bars_legend_row_marlin.pdf}}\\[1pt]
  \includegraphics[width=0.8\columnwidth]{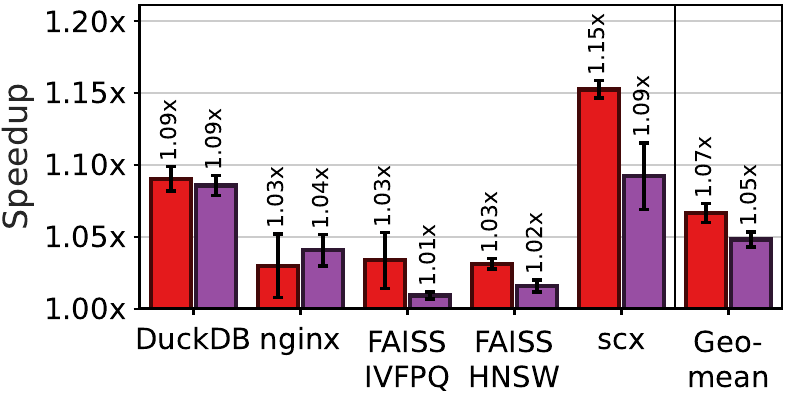}
  \caption{Rerun speedup of \shinkaevolve with and without \FINCH. Plots show mean speedup and standard error.}
  \label{fig:eval-shinka}
\end{figure}

%% file: figures/finch_convergence_relative.tex
\begin{figure}[t]
  \centering
  \includegraphics[width=0.8\columnwidth]{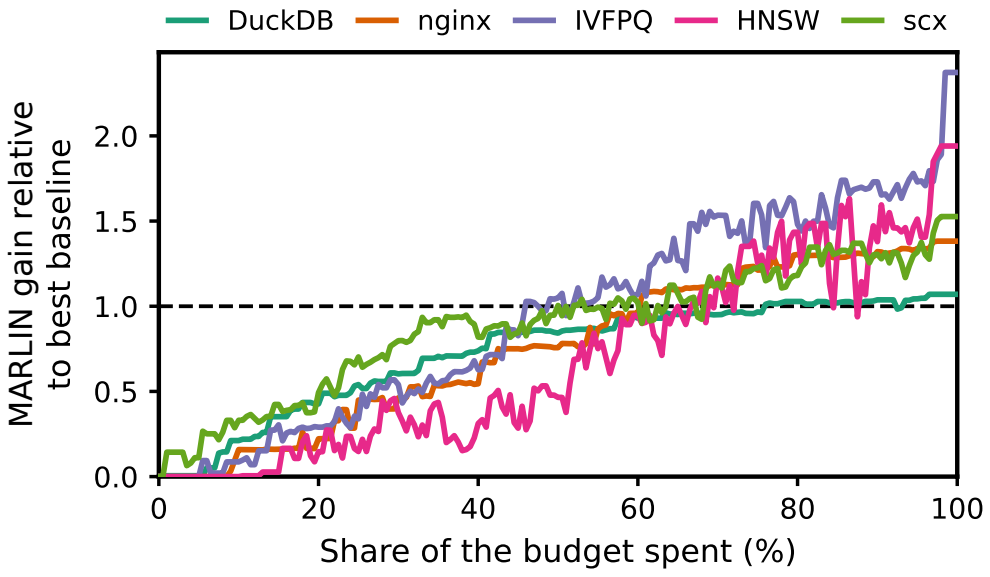}
  \caption{Convergence of \FINCH relative to the best distributed baseline of each system (dashed line).
  Each curve averages 10 searches.}
  \label{fig:finch-convergence}
\end{figure}

%% file: figures/eval_newsys_boxes.tex
\begin{figure}[t]
  \centering
  \includegraphics[width=\columnwidth]{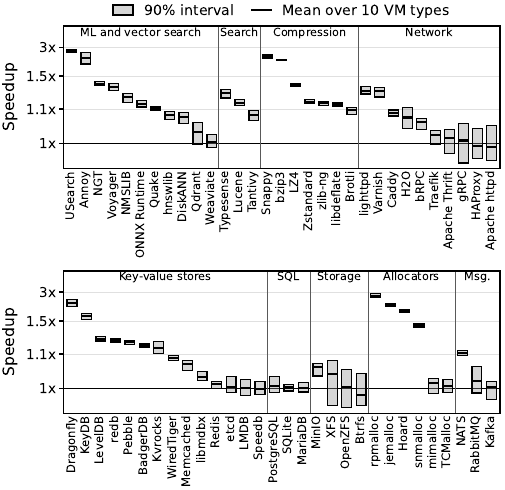}
  \caption{Speedup of the final \FINCH program on 61 additional systems, whose final and original programs we reran on 10 different Azure VM types. We used one search per system using GPT-6 Luna.}
  \label{fig:eval-newsys}
\end{figure}

%% file: 74_related.tex
\noindent\textbf{Evolutionary search.}
LLM-driven evolutionary search builds on early systems such as \funsearch and Algorithm Evolution using Large Language Models (AEL), which showed that repeated generation, evaluation, and reuse of candidates can improve algorithmic heuristics~\cite{funsearch, ael_search}.
\openevolve provides an open implementation of this style of search~\cite{openevolve}, while \alphaevolve, \pacevolve, \shinkaevolve, \Darwin, and SkyDiscover add richer agent pipelines, search policies for long runs, or modular control over the search loop~\cite{alphaevolve, shinka_evolve, pac_evolve, skydiscover, DarwinEvolutionaryAgentSwarms}.

\noindent\textbf{Avoiding variability.}
Some works try to sidestep measurement variability, each with its own trade-offs.
Many studies run evolution on a single machine or GPU~\cite{openevolve, pac_evolve, robust_kbench}.
This removes differences between machines during search, but run-to-run noise within a VM remains~\cite{TUNA}, evaluations can no longer run in parallel, and the result may overfit to that one machine.
\researchagents~\cite{ResearchDrivenAgents} keep parallelism by replacing noisy VMs and accepting only low-variance runs.
However, the remaining machines generally still vary in speed, and can change over time.
Other works replace the real system with a simulator or emulator~\cite{pie, barbarians_at_the_gate, let_barbarians_in, vulcan, policysmith, glia, coral}.
This gives up the fidelity of real hardware, and only works when an accurate simulator exists.

\noindent\textbf{Partial solutions.}
Several works handle one part of the problem, but none guides a distributed code search across machines and workloads.
TUNA~\cite{TUNA} tunes a fixed set of configuration parameters rather than editing code.
It flags configurations with high variance and uses system metrics to correct noisy scores, but it does not model multiple workloads.
It also cannot easily be extended to a dynamic search space.
\cudalone~\cite{cuda_l1} re-runs unusually large speedups on a second GPU to catch measurement flukes, but smaller errors below its fixed threshold go unnoticed, and the threshold requires tuning to fit each task.
\shinkaevolve~\cite{shinka_evolve} can run each candidate several times, optionally stopping early against a fixed threshold, to get a more stable score.
However, repeating runs on one worker cannot tell a gain specific to that machine from one that holds on every machine.
ECO~\cite{eco} converts CPU savings measured after deployment into normalized cores to account for differences in hardware speed, but does not use this to choose candidates during search.

%% file: 75_conclusion.tex
We presented \FINCH, a code evolution search strategy that treats program selection as a decision problem under noisy, machine and workload dependent measurements. 
\FINCH's model separates program improvements from favorable environments and noise, and its sampling policy measures only where a reading can change the decision.
Code evolution for large systems should be judged by robust deployed performance and the cost of finding it, not by the best single measurement observed during search.